\documentclass[sigconf,nonacm]{acmart}
\usepackage{multirow}
\usepackage{makecell}
\usepackage{url}

\newcommand{\paratitle}[1]{\noindent\textbf{#1}}

\author{Yujun Lin}
\orcid{0009-0006-5371-6450}
\affiliation{%
  \department{School of Cyberspace}
  \institution{Hangzhou Dianzi University}
  \city{Hangzhou}
  \state{Zhejiang}
  \country{China}
}
\email{24270531@hdu.edu.cn}

\author{Pengfei Jiao}
\orcid{0000-0003-1049-1002}
\affiliation{%
  \department{School of Cyberspace}
  \institution{Hangzhou Dianzi University}
  \city{Hangzhou}
  \state{Zhejiang}
  \country{China}
}
\affiliation{%
  \institution{Zhejiang Provincial Key Laboratory for Sensitive Data Security Protection and Confidentiality Management}
  \city{Hangzhou}
  \state{Zhejiang}
  \country{China}
}
\email{pjiao@hdu.edu.cn}

\author{Dalin Zhang}
\orcid{0000-0002-5869-6544}
\affiliation{%
  \institution{Hangzhou Dianzi University}
  \city{Hangzhou}
  \state{Zhejiang}
  \country{China}
}
\email{zhangdalin@hdu.edu.cn}

\author{Yuling Wang}
\correspondingauthor
\orcid{0000-0002-5804-9742}
\affiliation{%
  \department{School of Cyberspace}
  \institution{Hangzhou Dianzi University}
  \city{Hangzhou}
  \state{Zhejiang}
  \country{China}
}
\affiliation{%
  \institution{Zhejiang Provincial Key Laboratory for Sensitive Data Security Protection and Confidentiality Management}
  \city{Hangzhou}
  \state{Zhejiang}
  \country{China}
}
\email{wangyl0612@hdu.edu.cn}

\title{EGBO: Execution-Grounded Blueprint Optimization via Reinforcement Learning for RAG}
\setcopyright{none}
\titlenote{Author accepted manuscript. Accepted at WSDM 2027 (Main Track).}
\renewcommand{\shortauthors}{Lin et al.}

\begin{document}

\begin{abstract}
Retrieval-augmented generation (RAG) improves knowledge intensive question answering by grounding language-model answers in retrieved evidence. Yet retrieving the necessary evidence does not guarantee its effective downstream use. Once evidence availability is fixed, how that evidence is organized becomes a distinct, reasoner-dependent optimization target. We study this post-retrieval problem by holding both the retrieved evidence and downstream reasoner fixed and optimizing only a compact planner that generates structured reasoning blueprints. This formulation poses two challenges: useful blueprints are non-unique, making single-reference supervision incomplete, while evaluating every rollout by its realized answer utility requires a costly frozen-reasoner execution. We propose Execution-Grounded Blueprint Optimization (EGBO), an RL framework that decouples one-time execution calibration from repeated policy optimization. Before RL, an SFT-initialized planner samples candidate blueprints for each training question; the frozen reasoner executes each candidate once, and the realized utilities form a static, question-local cache. During RL, question-local similarity matching transfers these cached utilities to new rollouts as an execution-grounded proxy reward, combined with task and structure signals under standard GRPO. This design updates only the planner and requires no additional reasoner calls inside the policy-optimization loop. Across six QA datasets and two frozen reasoners, EGBO achieves the strongest aggregate performance among the evaluated RAG pipelines and improves macro-average EM and F1 over the strictly matched Base-GRPO control under both reasoners. Under controlled HotpotQA distractor injection, EGBO maintains higher answer accuracy and produces shorter complete planner outputs. At ten distractors, automatic reference-alignment diagnostics detect fewer positive distractor references for EGBO than Base-GRPO (0.86 vs. 2.33 per example), with high annotated support-chain retention (0.980 vs. 0.991). These observations concern complete blueprints, which include planner-generated answers as well as structured evidence. 
\end{abstract}

\maketitle

\section{Introduction}
\label{sec:introduction}

Retrieval-augmented generation (RAG) has become a central paradigm for knowledge-intensive tasks by grounding language-model responses in external evidence~\cite{lewis2020retrieval,gao2023retrievalsurvey}. Yet retrieving the necessary evidence does not guarantee that a downstream reasoner can use it effectively. This distinction is especially consequential in multi-document question answering, where relevant facts are distributed across documents and must be connected into a coherent reasoning chain~\cite{yang2018hotpotqa,trivedi2022musique}. Even when all required facts are present, their placement within the context can materially affect whether language models use them~\cite{liu2024lostmiddle}. Retrieval therefore determines evidence availability, but not downstream usability: answer quality also depends on how the retrieved evidence is organized for the particular reasoner that consumes it.

Most RAG research improves either evidence acquisition or post-retrieval context refinement. Evidence-acquisition methods alter what enters the context through iterative retrieval, adaptive retrieval, or reasoning-guided search~\cite{trivedi2023interleaving,jiang2023active,shao2023enhancing,jeong2024adaptive}. Post-retrieval methods instead transform the retrieved candidate pool through reranking and selection, evidence extraction, or context pruning and compression~\cite{xu2024recomp,pan2024llmlingua2,chirkova2025provence,hsia2025ragged}. Although effective, these methods primarily determine what evidence reaches the reasoner, not how fixed evidence should be organized for it. This motivates a complementary post-retrieval problem: how can we organize fixed evidence into a reasoning blueprint that exposes cross-document dependencies and better supports downstream reasoning?

We cast blueprint generation as policy optimization. Conditioned on a question and its fixed evidence, a planner decides which facts to emphasize, which cross-document dependencies to expose, and how to order them for downstream composition. Prior work on intermediate reasoning traces suggests that explicit reasoning structure can shape language-model behavior~\cite{wei2022chain,kojima2022large,yu2024chainofnote}. Outcome-based reinforcement learning (RL) is particularly suitable because it can reward any blueprint that induces high downstream utility, without prescribing a single canonical realization~\cite{shao2024deepseekmath}. Existing RL-for-RAG methods, however, largely optimize retrieval or ranking, often allowing policy updates to change the evidence available during reasoning~\cite{jin2025searchr1,zhuang2025rankr1}. They therefore do not isolate post-retrieval organization as an optimization target. We ask: \emph{Can RL optimize reasoning blueprints while holding both the retrieved evidence and downstream reasoner fixed?} To study this question under controlled conditions, we optimize only a compact blueprint planner, keeping evidence availability and reasoner capacity unchanged.

This controlled formulation poses two challenges. \emph{First, useful blueprints are non-unique, complicating reward design.} Multiple evidence orderings, dependency descriptions, and reasoning decompositions may support the same answer, while their ordering can itself affect model behavior~\cite{chen2024premiseorder}. Supervised imitation can initialize the planner from a reference blueprint, but cannot cover alternative valid realizations or determine which best serves the frozen reasoner. Blueprint quality must therefore be assessed through its downstream utility. \emph{Second, measuring this utility is costly.} Direct evaluation requires the frozen reasoner to execute every sampled blueprint and generate an answer, introducing repeated reasoner calls inside the RL loop. The central technical problem is thus to transfer a finite set of observed execution outcomes to new policy rollouts without invoking the reasoner during policy optimization.

To address these challenges, we propose \underline{E}xecution-\underline{G}rounded \underline{B}lueprint \underline{O}ptimization (EGBO), an RL framework that decouples the collection of execution feedback from repeated policy optimization. Before RL, the supervised planner samples a finite set of candidate blueprints for each training question; the frozen reasoner executes each candidate once, and the realized utilities form a static, question-local cache. During RL, each new rollout is matched against cached blueprints for the same question, and their similarity-weighted utilities provide an execution-grounded proxy reward. Combined with planner-side task and structure signals, this reward is optimized using standard GRPO. The cache remains read-only, only the compact planner is updated, and no additional reasoner calls occur inside the policy-optimization loop. At inference, neither the cache nor the reward machinery is used.
Across six QA datasets and two frozen reasoners, EGBO achieves the strongest aggregate performance among the evaluated RAG pipelines. Under strictly matched settings, it improves macro-average EM and F1 over Base-GRPO for both reasoners. Additional analyses show that EGBO retains its advantage as distractors increase and produces more compact planner outputs with fewer distractor references while preserving near-complete support-chain coverage.
Our contributions are summarized as follows:
\begin{itemize}
\item We formulate reasoning-blueprint generation as a distinct, reasoner-dependent post-retrieval optimization problem, separating evidence availability from its organization for downstream reasoning.

\item We propose EGBO, which decouples execution calibration from policy optimization through a static, question-local cache and similarity-based execution proxies, requiring no additional reasoner calls inside the RL loop.

\item Across six QA datasets and two frozen reasoners, EGBO achieves the strongest aggregate performance among the evaluated RAG pipelines and consistently improves over the strictly matched Base-GRPO control. Controlled distractor experiments and planner-output diagnostics further reveal an advantage under retrieval noise and patterns consistent with more selective evidence organization.
\end{itemize}

\section{Related Work}

\subsection{Retrieval-Augmented Generation}

Retrieval-augmented generation (RAG) grounds language-model outputs in non-parametric evidence retrieved from external corpora~\cite{lewis2020retrieval}. Early RAG systems typically retrieve a fixed number of passages in a single step and directly condition answer generation on the resulting context. Subsequent work makes evidence acquisition more adaptive to the question and the evolving generation state. Active and adaptive RAG methods determine when retrieval is necessary or select retrieval strategies according to question complexity~\cite{jiang2023active,jeong2024adaptive,cheng2024uar}. Self-RAG jointly learns to retrieve, generate, and critique through reflection tokens, whereas CRAG evaluates retrieval quality and triggers corrective retrieval actions when the initial evidence is unreliable~\cite{asai2024selfrag,yan2024crag}. For multi-hop questions, iterative systems alternate question decomposition, retrieval, and intermediate reasoning~\cite{he2026bootstrapping}, while graph-based approaches expose entity relations and cross-document connectivity to support structured evidence acquisition~\cite{gutierrez2024hipporag,luo2025gfmragnips}. These methods primarily improve which evidence becomes available to the generator.
A complementary line of work focuses on processing retrieved candidates before generation. RankRAG instruction-tunes a single model for both context ranking and answer generation~\cite{yu2024rankrag}. RECOMP learns extractive or abstractive compressors according to downstream task utility~\cite{xu2024recomp}, while LongLLMLingua and LLMLingua-2 reduce context length through query-aware or task-agnostic prompt compression~\cite{jiang2024longllmlingua,pan2024llmlingua2}. Provence combines context pruning with optional reranking to remove irrelevant passages~\cite{chirkova2025provence}. Rather than preserving a textual context, COCOM and FlexRAG encode retrieved evidence into compact learned representations that can be consumed by the generator~\cite{rau2025cocom,wu2025flexrag}. Collectively, these approaches improve context quality or efficiency through ranking, selection, compression, or representation learning.
Other methods construct reasoning-oriented textual intermediates. Chain-of-Note produces document-level notes to mitigate retrieval noise~\cite{yu2024chainofnote}; RankCoT refines candidate reasoning traces using retrieved passages~\cite{wu2025rankcot}; and Ext2Gen aligns sentence extraction with answer generation to balance evidence precision and coverage~\cite{song2026ext2gen}. These methods demonstrate the value of reasoning-oriented context transformation, yet leave open a distinct post-retrieval problem: how to organize an unchanged evidence set for a fixed reasoner according to the downstream utility that organization actually induces.

\subsection{Reinforcement Learning for RAG}

Reinforcement learning has been applied across the RAG pipeline, with different methods optimizing different control points. One line of work improves individual components using task-specific feedback. At the generation stage, Trustworthy Alignment trains the answer model to prioritize contextual evidence over conflicting parametric knowledge~\cite{zhang2024trustworthy}. At the retrieval stage, Rank-R1 learns a reasoning-based reranker from relevance supervision~\cite{zhuang2025rankr1}, whereas BAR-RAG uses downstream feedback to train a generator-aware evidence selector~\cite{sun2026barrag}.
A second line of work treats retrieval itself as part of a sequential decision process. Search-R1 learns to issue multiple queries from answer-level rewards~\cite{jin2025searchr1}; R1-Searcher first incentivizes valid retrieval behavior and then optimizes answer correctness~\cite{song2025r1searcher}; and ReSearch uses GRPO to learn when and how to retrieve without supervised reasoning traces~\cite{chen2025research}. Because terminal rewards provide coarse supervision for long retrieval--reasoning trajectories, R3-RAG supplements answer correctness with relevance-based verification of intermediate retrievals~\cite{li2025r3rag}, while ProRAG further employs a learned process reward model to evaluate intermediate retrieval and reasoning steps alongside global outcomes~\cite{wang2026prorag}.
Taken together, these methods use RL to adapt the generator, select evidence, or control an evolving retrieval--reasoning trajectory. EGBO isolates a complementary optimization problem: with both the retrieved evidence and downstream reasoner fixed, it learns only how to organize the available evidence through an intermediate blueprint policy, supervised by the utility realized by the frozen reasoner.

\begin{figure*}[t]
  \centering
  \includegraphics[width=0.95\textwidth]{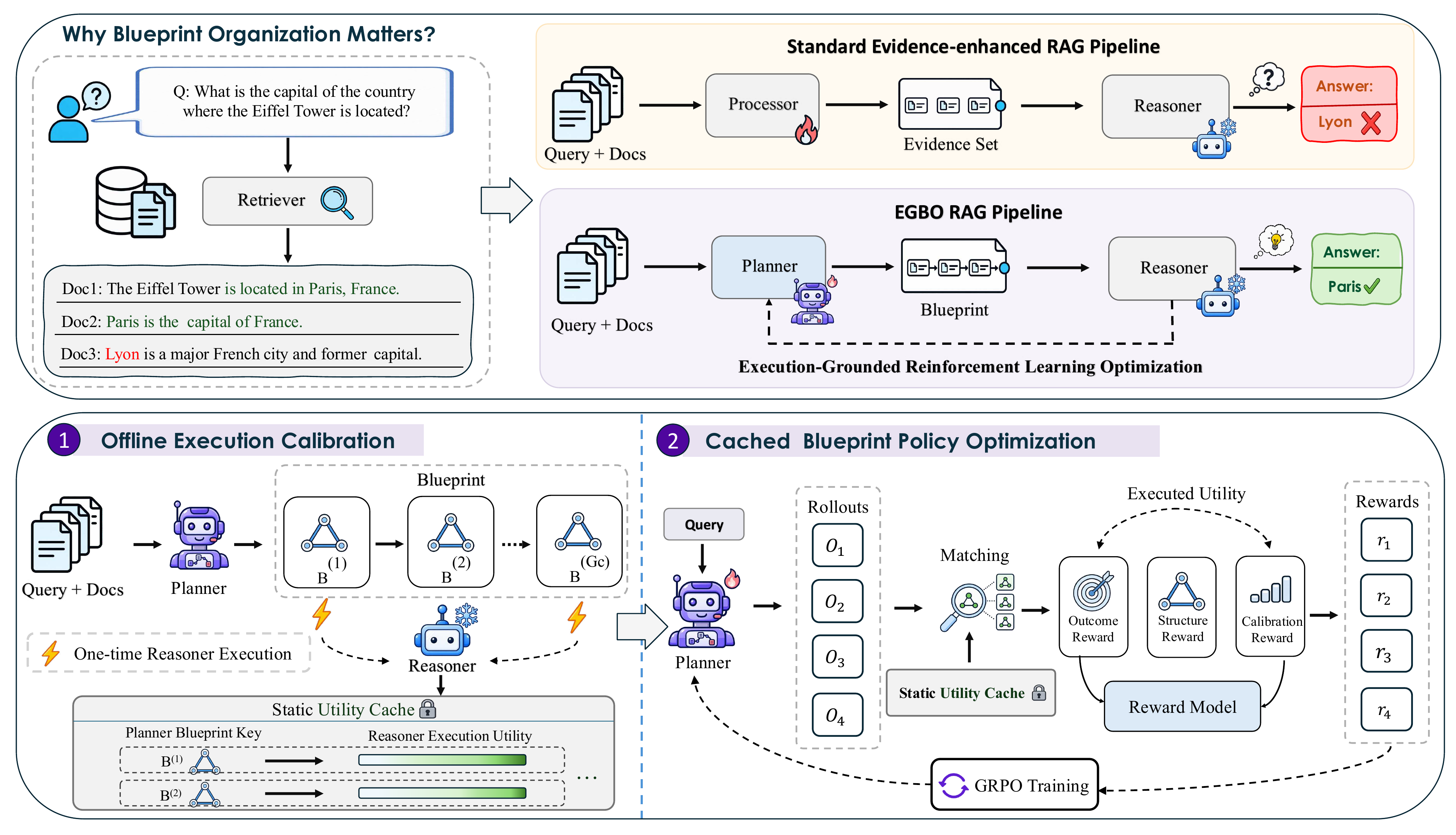}
    \caption{\textbf{Overview of EGBO.} \textbf{Top:} With retrieved evidence and the reasoner fixed, EGBO learns a planner that organizes evidence into a question-conditioned blueprint for downstream reasoning. \textbf{Bottom:} Candidate blueprints are first executed once to build a static, question-local utility cache. During GRPO, token-level F1 matching transfers cached utilities to new rollouts as an execution-grounded proxy reward, combined with planner-side task and structure rewards. Only the planner is updated; the cache and reasoner remain fixed, with no reasoner calls inside the optimization loop. }
  \Description{Two-stage EGBO overview. The top compares a standard retrieval-augmented generation pipeline with a blueprint-planning pipeline for the same question and retrieved evidence. The bottom shows offline execution of sampled blueprints to build a static utility cache, followed by similarity-based reward assignment and GRPO training of the planner while the answer reasoner remains frozen.}
  \label{fig:overview}
\end{figure*}

\section{Problem Formulation}
\label{sec:problem}

\paratitle{Blueprint Planning for RAG.}
For each question $q$, a retrieval pipeline $\mathcal{R}$ returns a
ranked sequence of $K$ documents:
\begin{equation}
D_q=\mathcal{R}(q)=(d_1,\ldots,d_K).
\label{eq:retrieval}
\end{equation}
A conventional RAG pipeline directly presents the retrieved documents
to a downstream reasoner, producing:
\begin{equation}
\hat a_{\mathrm{RAG}}=\pi^R(q,D_q).
\label{eq:vanilla_rag}
\end{equation}

We instead introduce a trainable blueprint planner between retrieval
and answer generation. Once $D_q$ has been retrieved, it is held fixed:
the planner cannot issue additional queries, and neither the retrieval
pipeline nor the downstream reasoner is updated. Conditioned on the
question and fixed evidence, the planner generates a complete blueprint:
\begin{equation}
B\sim\pi_\theta(\cdot\mid q,D_q).
\label{eq:blueprint_policy}
\end{equation}
The complete blueprint $B$ serves as a unified input to the reasoner, organizing document-linked evidence, cross-document dependencies, reasoning order, and selective evidence use while including the planner-side answer. When needed, reward-specific fields are deterministically parsed from this same output.

The frozen reasoner receives the question and the complete blueprint:
\begin{equation}
\hat a=\pi^R(q,B).
\label{eq:reasoner_execution}
\end{equation}
The resulting pipeline is:
\begin{equation}
q\xrightarrow{\mathcal{R}}D_q,\qquad
(q,D_q)\xrightarrow{\pi_\theta}B,\qquad
(q,B)\xrightarrow{\pi^R}\hat a.
\label{eq:pipeline}
\end{equation}
This formulation holds evidence availability and reasoner parameters
fixed and treats post-retrieval blueprint planning as the sole
trainable stage. Because the reasoner executes the complete blueprint,
the downstream outcome evaluates the full planner-generated interface,
rather than an isolated plan component.

\paratitle{Execution-Grounded Objective.}
We assess a blueprint by the answer produced by the frozen reasoner. Let $\mathcal{A}_q$ denote the accepted answer aliases for question $q$. The realized execution utility is:
\begin{equation}
U_{\mathrm{exec}}(B;q)
=
\frac{1}{2}\mathrm{EM}(\hat a,\mathcal{A}_q)
+
\frac{1}{2}\mathrm{F1}(\hat a,\mathcal{A}_q),
\label{eq:execution_utility}
\end{equation}
where $\hat a=\pi^R(q,B)$ and each metric takes the maximum score over
the accepted aliases. This quantity is an observed downstream outcome
obtained by actually executing the complete blueprint with the frozen
reasoner.
The ideal planner objective maximizes expected execution utility:
\begin{equation}
J_{\mathrm{exec}}(\theta)
=
\mathbb{E}_{q\sim\mathcal{Q}_{\mathrm{train}}}
\left[
\mathbb{E}_{B\sim\pi_\theta(\cdot\mid q,D_q)}
\left[
U_{\mathrm{exec}}(B;q)
\right]
\right],
\label{eq:ideal_objective}
\end{equation}
where $\mathcal{Q}_{\mathrm{train}}$ is the empirical training-question distribution. Because utility is determined by downstream outcomes, the objective admits multiple effective blueprints without prescribing a canonical target.

\paratitle{Practical Barriers.}
Operationalizing this objective poses two challenges. Single-reference imitation provides incomplete supervision over the non-unique blueprint space, whereas direct evaluation requires a frozen-reasoner execution for every rollout. EGBO addresses both by collecting a finite set of realized outcomes before RL and transferring them to rollouts during policy optimization.

\section{Method}
\label{sec:method}

Figure~\ref{fig:overview} provides an overview of EGBO. The method
follows three stages. We first initialize a structured blueprint
planner through supervised fine-tuning. We then execute a finite set
of complete blueprints with the frozen reasoner and reuse their
realized outcomes to construct an execution-grounded planner reward.
Finally, we optimize the planner using standard GRPO. The central
design is to separate one-time execution calibration from repeated
policy updates: EGBO changes the reward supervision supplied to GRPO,
rather than its policy-update rule.

\subsection{Blueprint Planner Initialization}
\label{sec:planner_initialization}
Before execution-grounded optimization, the planner must reliably produce valid, task-relevant blueprints. Supervised demonstrations establish task competence and output structure but cannot capture the non-unique blueprint space or identify which realizations best serve the frozen reasoner. We therefore use filtered teacher trajectories to initialize the candidate distribution, leaving reasoner-dependent preferences to execution-grounded optimization.

\paratitle{Teacher-Trajectory Synthesis.}
We construct supervised data from filtered teacher-generated
trajectories that follow the complete blueprint format. Each trajectory
provides a unified reasoning interface containing document-linked
reasoning, evidence organization, and the required planner-side answer.
These trajectories provide task and format demonstrations; they are
not execution-grounded labels and do not prescribe a unique optimal
blueprint.

\paratitle{SFT Warm Start.}
Let $\mathcal{D}_{\mathrm{SFT}}$
denote the filtered teacher-trajectory dataset. Each complete blueprint
$B_j^\star$ is serialized into $L_j$ tokens
$(b_{j,1}^\star,\ldots,b_{j,L_j}^\star)$. We initialize the planner by
minimizing the autoregressive negative log-likelihood:
\begin{equation}
\mathcal{L}_{\mathrm{SFT}}(\theta)
=
-\frac{1}{|\mathcal{D}_{\mathrm{SFT}}|}
\sum_{j=1}^{|\mathcal{D}_{\mathrm{SFT}}|}
\sum_{\ell=1}^{L_j}
\log
\pi_\theta
\left(
b_{j,\ell}^\star
\mid
q_j,D_{q_j},b_{j,<\ell}^\star
\right).
\label{eq:sft_objective}
\end{equation}
This objective yields the initial policy $\pi_{\theta_0}$, providing a
structured and task-aware distribution for candidate sampling. It
teaches blueprint format and task competence but neither distinguishes
among valid realizations nor evaluates their execution utility
$U_{\mathrm{exec}}$. Throughout SFT, only $\theta$ is updated; the
retrieval pipeline $\mathcal{R}$ and downstream reasoner $\pi^R$ remain
fixed.

\subsection{Execution-Grounded Blueprint Reward}
\label{sec:planner_reward}
Approximating the ideal objective without per-rollout reasoner execution requires extending finite offline outcomes to an evolving blueprint policy. EGBO executes a finite candidate set before RL, stores the realized outcomes in static question-local caches, and transfers their utilities to new rollouts through question-local similarity. The resulting proxy is combined with supporting task and structure signals to form the complete planner reward.

\paratitle{Offline Execution Calibration.}
For each training question $q_j$, the initialized planner samples
$G_c$ complete candidate blueprints:
\begin{equation}
B_j^{(g)}
\sim
\pi_{\theta_0}(\cdot\mid q_j,D_{q_j}),
\qquad
g=1,\ldots,G_c.
\label{eq:cache_candidates}
\end{equation}
Each complete candidate is executed once by the frozen reasoner:
\begin{equation}
\hat a_j^{(g)}
=
\pi^R(q_j,B_j^{(g)}),
\qquad
u_j^{(g)}
=
U_{\mathrm{exec}}(B_j^{(g)};q_j).
\label{eq:candidate_execution}
\end{equation}
Thus, $u_j^{(g)}$ records the realized downstream utility of the complete blueprint $B_j^{(g)}$. The candidates provide multiple execution-scored anchors per question without prescribing a canonical blueprint.

\paratitle{Static Question-Local Cache.}
For matching, we deterministically extract the structured reasoning view from each complete blueprint:
\begin{equation}
b_j^{(g)}
=
\mathcal{E}_{\mathrm{bp}}(B_j^{(g)}),
\qquad
\mathcal{C}_j
=
\left\{
\left(b_j^{(g)},u_j^{(g)}\right)
\right\}_{g=1}^{G_c}.
\label{eq:execution_cache}
\end{equation}
This extraction does not define a separate planner output: $b_j^{(g)}$
is only the view used for cache matching, whereas $u_j^{(g)}$ is
obtained by executing the corresponding complete blueprint
$B_j^{(g)}$. Each cache $\mathcal{C}_j$ is written once before
reinforcement learning and remains static, question-local, and
read-only thereafter.

\paratitle{Question-Local Utility Transfer.}
During policy optimization, the current planner samples a group of
complete blueprint rollouts:
\begin{equation}
B_j^{(r)}
\sim
\pi_\theta(\cdot\mid q_j,D_{q_j}),
\qquad
r=1,\ldots,G_r.
\label{eq:current_rollouts}
\end{equation}
For reward computation, we parse the matching view and answer field
from the same complete blueprint:
\begin{equation}
b_j^{(r)}
=
\mathcal{E}_{\mathrm{bp}}(B_j^{(r)}),
\qquad
a_j^{(r)}
=
\mathcal{E}_{\mathrm{ans}}(B_j^{(r)}).
\label{eq:rollout_views}
\end{equation}
The former is used only for cache matching, while the latter supplies
the planner-side task signal.
Each rollout is compared only with cached anchors for the same
question:
\begin{equation}
s_j^{(r,g)}
=
\mathrm{Sim}\!\left(
b_j^{(r)},b_j^{(g)}
\right),
\label{eq:blueprint_similarity}
\end{equation}
where $\mathrm{Sim}$ is token-level F1 computed using normalized
multiset token overlap. Given a fixed threshold $\tau$, we select the
strongest eligible similarity-discounted utility:
\begin{equation}
m_j^{(r)}
=
\max
\left(
\left\{
s_j^{(r,g)}u_j^{(g)}
:
s_j^{(r,g)}\geq\tau
\right\}
\cup\{0\}
\right).
\label{eq:matched_utility}
\end{equation}

Let the mean cached utility for question $q_j$ be:
\begin{equation}
\bar u_j
=
\frac{1}{G_c}
\sum_{g=1}^{G_c}u_j^{(g)}.
\label{eq:mean_cache_utility}
\end{equation}
The execution-grounded proxy reward is then:
\begin{equation}
r_{\mathrm{calib},j}^{(r)}
=
\begin{cases}
\operatorname{clip}_{[0,1]}\!\left(m_j^{(r)}\right),
& m_j^{(r)}>0,\\[2mm]
\operatorname{clip}_{[0,1]}\!\left(\bar u_j\right),
& m_j^{(r)}=0.
\end{cases}
\label{eq:calibration_reward}
\end{equation}
The fallback applies when no eligible anchor yields a positive
similarity-weighted utility. Although the source values are realized
frozen-reasoner outcomes, their assignment to an unexecuted rollout is
similarity based. Accordingly, $r_{\mathrm{calib}}$ is an
execution-grounded proxy reward, not the true execution utility of the
current rollout.

\paratitle{Task and Structure Supervision.}
The complete planner reward additionally retains the task and format
signals used to train a valid blueprint interface. Let
$\mathcal{A}_j$ denote the accepted answer aliases for $q_j$. The
planner-side task reward is:
\begin{equation}
r_{\mathrm{acc},j}^{(r)}
=
\frac{1}{2}
\mathrm{EM}(a_j^{(r)},\mathcal{A}_j)
+
\frac{1}{2}
\mathrm{F1}(a_j^{(r)},\mathcal{A}_j).
\label{eq:planner_accuracy_reward}
\end{equation}
The structure reward $r_{\mathrm{str},j}^{(r)}$ checks the expected
reasoning delimiters, a non-empty parsed reasoning view, at least two
numbered reasoning steps, and the required answer marker. These two
signals provide supporting task and interface supervision rather than
the execution-grounded contribution of EGBO.

\paratitle{Complete Planner Reward.}
At training step $t$, the three signals are combined as:
\begin{equation}
r_{t,j}^{(r)}
=
\lambda_{\mathrm{calib}}(t)
r_{\mathrm{calib},j}^{(r)}
+
\lambda_{\mathrm{acc}}(t)
r_{\mathrm{acc},j}^{(r)}
+
\lambda_{\mathrm{str}}(t)
r_{\mathrm{str},j}^{(r)}.
\label{eq:planner_reward}
\end{equation}
During the initial warm-up $t\leq T_w$, we set
$\lambda_{\mathrm{calib}}(t)=0$ and optimize the task and structure
signals. For $t>T_w$, the execution-grounded proxy is activated.
Therefore, the realized utility $U_{\mathrm{exec}}$, the transferred
proxy $r_{\mathrm{calib}}$, and the complete planner reward $r_t$
represent three distinct levels of supervision.

\subsection{Blueprint Policy Optimization}
\label{sec:policy_optimization}
Given the constructed reward, EGBO optimizes the planner with standard GRPO while preserving the fixed-evidence pipeline. GRPO compares only current-policy rollouts, while cached candidates remain fixed reward anchors outside the comparison groups; only planner parameters are updated, and no additional frozen-reasoner executions occur within the optimization loop.

\paratitle{Group-Relative Policy Update.}
For each question $q_j$, the $G_r$ current-policy rollouts in
Equation~\ref{eq:current_rollouts} form a GRPO comparison group.
Standard GRPO converts their complete rewards
$\{r_{t,j}^{(r)}\}_{r=1}^{G_r}$ into group-relative advantages and
applies its standard policy-update objective. EGBO therefore augments
GRPO with execution-grounded reward supervision while retaining the
original optimizer and update rule.
The rollout index $r=1,\ldots,G_r$ refers to samples from the evolving
policy, whereas $g=1,\ldots,G_c$ indexes the fixed candidates used for
cache construction. The cached candidates are reward anchors and do
not participate in the online GRPO comparison group.

\paratitle{Optimization Boundary.}
Only the planner parameters $\theta$ receive gradients. The retrieval
pipeline, downstream reasoner, execution caches, output parsers,
similarity computation, and reward functions remain fixed. Cached
execution outcomes influence learning only through
Equation~\ref{eq:planner_reward}; no additional frozen-reasoner calls
are introduced inside the GRPO loop.

\paratitle{Training and Inference.}
During training, the SFT-initialized planner first generates cache
candidates, each of which is executed once by the frozen reasoner.
The resulting caches remain read-only throughout GRPO, during which
gold answer aliases are used only for training rewards and only the
planner is updated.

At inference, the optimized planner $\pi_{\theta^\star}$ generates a
complete blueprint and the frozen reasoner executes it:
\begin{equation}
B
\sim
\pi_{\theta^\star}(\cdot\mid q,D_q),
\qquad
\hat a
=
\pi^R(q,B).
\label{eq:inference}
\end{equation}
The training cache, gold answers, similarity computation, and reward functions are unused, and all parameters remain fixed.

\begin{table*}[!t]
\centering
\scriptsize
\setlength{\tabcolsep}{2.4pt}
\resizebox{\textwidth}{!}{%
\begin{tabular}{l*{7}{cc}}
\toprule
& \multicolumn{2}{c}{2Wiki}
& \multicolumn{2}{c}{HotpotQA}
& \multicolumn{2}{c}{MuSiQue}
& \multicolumn{2}{c}{NQ}
& \multicolumn{2}{c}{PopQA}
& \multicolumn{2}{c}{TriviaQA}
& \multicolumn{2}{c}{\textbf{Avg.}} \\
\cmidrule(lr){2-3}
\cmidrule(lr){4-5}
\cmidrule(lr){6-7}
\cmidrule(lr){8-9}
\cmidrule(lr){10-11}
\cmidrule(lr){12-13}
\cmidrule(lr){14-15}
Method & EM & F1 & EM & F1 & EM & F1 & EM & F1 & EM & F1 & EM & F1 & EM & F1 \\
\midrule

\multicolumn{15}{c}{\textbf{Qwen3.5-0.8B  Reasoner}} \\
\midrule

Raw RAG
& 0.221 & 0.270
& 0.312 & 0.411
& 0.071 & 0.145
& 0.288 & 0.389
& 0.348 & 0.394
& 0.301 & 0.384
& 0.257 & 0.332 \\

BGE-Reranker
& 0.223 & 0.270
& 0.312 & 0.410
& 0.081 & 0.151
& 0.323 & 0.421
& \textbf{0.391} & 0.442
& 0.345 & 0.442
& 0.279 & 0.356 \\

Provence
& 0.208 & 0.253
& 0.296 & 0.388
& 0.077 & 0.136
& 0.306 & 0.406
& 0.345 & 0.394
& 0.383 & 0.464
& 0.269 & 0.340 \\

RECOMP-Ext.
& 0.212 & 0.261
& 0.278 & 0.361
& 0.067 & 0.137
& 0.269 & 0.360
& 0.322 & 0.366
& 0.296 & 0.375
& 0.241 & 0.310 \\

LLMLingua-2
& 0.198 & 0.231
& 0.206 & 0.291
& 0.036 & 0.105
& 0.211 & 0.301
& 0.266 & 0.312
& 0.251 & 0.325
& 0.195 & 0.261 \\

Base-GRPO
& \underline{0.329} & \underline{0.405}
& \underline{0.425} & \underline{0.564}
& \underline{0.134} & \textbf{0.233}
& \underline{0.344} & \underline{0.469}
& \underline{0.389} & \textbf{0.452}
& \underline{0.469} & \underline{0.564}
& \underline{0.348} & \underline{0.448} \\

EGBO (Ours)
& \textbf{0.443} & \textbf{0.501}
& \textbf{0.486} & \textbf{0.595}
& \textbf{0.146} & \underline{0.229}
& \textbf{0.357} & \textbf{0.477}
& \textbf{0.391} & \underline{0.447}
& \textbf{0.473} & \underline{0.562}
& \textbf{0.383} & \textbf{0.468} \\

\midrule

\multicolumn{15}{c}{\textbf{Qwen3-1.7B Reasoner}} \\
\midrule

Raw RAG
& 0.181 & 0.221
& 0.281 & 0.368
& 0.068 & 0.118
& 0.353 & 0.439
& 0.327 & 0.361
& 0.336 & 0.396
& 0.258 & 0.317 \\

BGE-Reranker
& 0.147 & 0.177
& 0.285 & 0.376
& 0.073 & 0.125
& \textbf{0.377} & \underline{0.462}
& \textbf{0.403} & \underline{0.439}
& \underline{0.412} & \underline{0.494}
& 0.283 & 0.346 \\

Provence
& 0.171 & 0.200
& 0.262 & 0.350
& 0.074 & 0.123
& 0.339 & 0.427
& 0.346 & 0.378
& 0.418 & 0.506
& 0.268 & 0.331 \\

RECOMP-Ext.
& 0.151 & 0.181
& 0.237 & 0.318
& 0.072 & 0.123
& 0.299 & 0.380
& 0.300 & 0.340
& 0.361 & 0.441
& 0.237 & 0.297 \\

LLMLingua-2
& 0.134 & 0.176
& 0.188 & 0.271
& 0.064 & 0.111
& 0.255 & 0.341
& 0.269 & 0.311
& 0.295 & 0.372
& 0.201 & 0.264 \\

Base-GRPO
& \underline{0.339} & \underline{0.394}
& \underline{0.447} & \underline{0.571}
& \underline{0.133} & \underline{0.215}
& 0.348 & 0.470
& 0.356 & 0.428
& 0.463 & 0.557
& \underline{0.348} & \underline{0.439} \\

EGBO (Ours)
& \textbf{0.436} & \textbf{0.495}
& \textbf{0.481} & \textbf{0.586}
& \textbf{0.154} & \textbf{0.235}
& \underline{0.374} & \textbf{0.488}
& \underline{0.391} & \textbf{0.458}
& \textbf{0.491} & \textbf{0.579}
& \textbf{0.388} & \textbf{0.474} \\

\bottomrule
\end{tabular}}
\caption{Post-retrieval QA performance under two frozen answer reasoners. Macro Avg. denotes the six-dataset macro average over EM/F1. Bold and underline denote the best and second-best values within each reasoner block, respectively. Fixed processors transform a frozen Top-20 pool, whereas Raw and the blueprint methods use the original Top-5.}
\label{tab:overall}
\end{table*}

\section{Experiments}

Our experiments address four questions: \textbf{(Q1)} How does EGBO compare with representative RAG pipelines and the matched GRPO control? \textbf{(Q2)} How does execution-grounded supervision shape reward dynamics? \textbf{(Q3)} How robust is EGBO to controlled retrieval noise, and what evidence-reference patterns accompany this robustness? \textbf{(Q4)} How does execution-grounded optimization affect planner-output compactness?

\subsection{Experimental Setup}

\paratitle{Training Data.}
We construct both training stages from the training splits of HotpotQA~\cite{yang2018hotpotqa}, 2WikiMultiHopQA~\cite{ho20202wikimultihopqa}, and MuSiQue~\cite{trivedi2022musique}. For supervised initialization, we sample 150 questions per dataset and retain 450 filtered teacher-generated trajectories. For GRPO, we sample a disjoint set of 1,000 additional questions per dataset, yielding 3,000 optimization questions. Within each stage, examples from the three datasets are pooled and shuffled.

\paratitle{Evaluation Datasets.}
We evaluate on six QA benchmarks, using 1,000 questions from each.
HotpotQA~\cite{yang2018hotpotqa},
2WikiMultiHopQA~\cite{ho20202wikimultihopqa}, and
MuSiQue~\cite{trivedi2022musique} represent multi-hop QA tasks requiring
evidence composition. Following GFM-RAG~\cite{luo2025gfmragnips}, we
use its corresponding fixed 1,000-question manifests for these
benchmarks. Natural Questions~\cite{kwiatkowski2019natural},
TriviaQA~\cite{joshi2017triviaqa}, and
PopQA~\cite{mallen2023popqa} cover open-domain factual QA using their
predefined 1,000-question evaluation manifests. The main comparison spans all six datasets; planner-scale and retrieval-pipeline analyses use the three multi-hop benchmarks.

\paratitle{Baselines.}
We compare EGBO with Raw, BGE-Reranker~\cite{li2023making,chen2024bge},
RECOMP-Extractive~\cite{xu2024recomp}, Provence~\cite{chirkova2025provence},
LLMLingua-2~\cite{pan2024llmlingua2} and Base-GRPO. The first five provide cross-family
references spanning unprocessed retrieval, reranking, and context
processing. For the main comparison, we construct a single retrieval
index using BAAI/bge-base-en-v1.5~\cite{xiao2023cpack}, precompute a
ranked candidate list for each question, and hold the resulting rankings
fixed. Raw forwards the original Top-5 retrieved documents. The
post-retrieval processors receive a fixed Top-20 candidate pool:
BGE-Reranker reranks this pool using
BAAI/bge-reranker-v2-m3~\cite{li2023making,chen2024bge} and forwards
its Top-5 documents, whereas RECOMP-Extractive, Provence, and
LLMLingua-2 process the same pool following their respective
procedures. Base-GRPO and EGBO instead operate directly on the original
Top-5 documents. Because input protocols differ across method families, these results provide contextual pipeline-level comparisons rather than identical-input controls.
Base-GRPO is the strictly matched control, differing from EGBO only in the omission of the execution-grounded proxy reward $(r_{\mathrm{calib}})$. The two methods share the planner architecture, SFT initialization, GRPO training questions, fixed retrieved evidence, frozen answer reasoner, rollout configuration, policy-update budget, and optimization settings. This comparison isolates the contribution of EGBO's execution-grounded proxy supervision.

\paratitle{Metrics.}
Following standard QA evaluation~\cite{yang2018hotpotqa}, we report
Exact Match (EM) and answer-level token F1. For questions with multiple
accepted answer aliases, both metrics take the maximum score over aliases
after canonical normalization. Empty or failed predictions remain in
the 1,000-question denominator and receive zero credit.

\paratitle{Implementation Details.}
Both Base-GRPO and EGBO use Qwen3-1.7B~\cite{qwen3technicalreport} as the trainable blueprint planner in the main comparison, while the planner-scale analysis compares Qwen3-0.6B and Qwen3-1.7B. We evaluate with frozen Qwen3.5-0.8B~\cite{qwen35} and Qwen3-1.7B reasoners. Retrieval results are precomputed and fixed: NaiveRAG builds Top-20 candidate lists from 512-token chunks with 50-token overlap using LlamaIndex \texttt{VectorStoreIndex}, the \texttt{SimpleVector\\Store} backend, and BAAI/bge-base-en-v1.5 embeddings, whereas GFM-RAG follows its original configuration~\cite{luo2025gfmragnips}; both pipelines provide the Top-5 documents to the planner. EGBO samples $G_c=6$ candidate blueprints per question to construct the read-only cache, uses rollout groups of size $G_r=6$, and sets the matching threshold to $\tau=0.15$. For the first $T_w=100$ updates, the reward is $0.70r_{\mathrm{acc}}+0.30r_{\mathrm{str}}$; thereafter, it becomes $0.20r_{\mathrm{calib}}+0.77r_{\mathrm{acc}}+0.03r_{\mathrm{str}}$. Throughout GRPO, the retrieval outputs, reasoner, and execution cache remain fixed, and only the blueprint planner is updated.

\begin{figure}[!t]
  \centering
  \includegraphics[width=0.95\columnwidth]{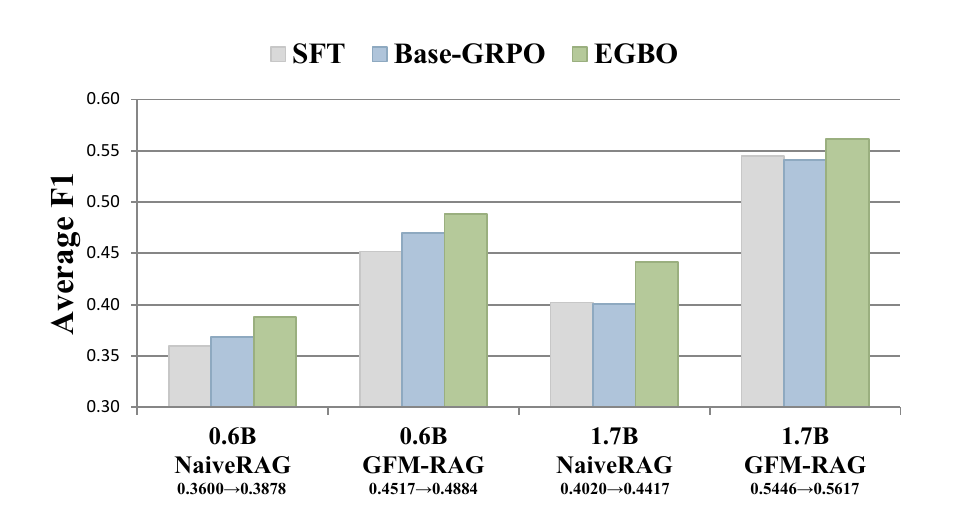}
  \caption{Macro-average F1 across the three multi-hop QA datasets for each planner scale and retrieval pipeline, using the Qwen3.5-0.8B frozen reasoner. Annotations report the SFT and EGBO F1 scores, respectively (SFT $\rightarrow$ EGBO); Base-GRPO is included for comparison.}
  \Description{Grouped bars compare SFT, Base-GRPO, and EGBO macro-average F1 for 0.6B and 1.7B planners under NaiveRAG and GFM-RAG. The four annotations show SFT-to-EGBO F1 values: 0.3600 to 0.3878, 0.4517 to 0.4884, 0.4020 to 0.4417, and 0.5446 to 0.5617, respectively.}
  \label{fig:scale_retrieval}
\end{figure}

\subsection{Main Results (Q1)}

Table~\ref{tab:overall} reports the six-dataset comparison under two frozen answer reasoners, while Figure~\ref{fig:scale_retrieval} examines the matched results across planner scales and retrieval pipelines.

\paratitle{EGBO improves aggregate performance over the matched baseline under both reasoners.}
Relative to Base-GRPO, EGBO improves the six-dataset macro-average EM and F1 in both reasoner settings. With Qwen3.5-0.8B, the gains are 3.4 and 2.0 percentage points in EM and F1, corresponding to relative improvements of 9.9\% and 4.6\%. With Qwen3-1.7B, the respective gains are 4.0 and 3.4 points, or 11.5\% and 7.8\% relatively. Because EGBO and Base-GRPO differ only in the execution-grounded proxy reward, these matched gains support the contribution of proxy supervision derived from cached frozen-reasoner outcomes. EGBO also attains the highest macro-average EM and F1 among all evaluated pipelines under both reasoners, although this cross-family comparison remains contextual because their input protocols differ.

\begin{figure*}[htbp]
\centering
\includegraphics[width=\textwidth]{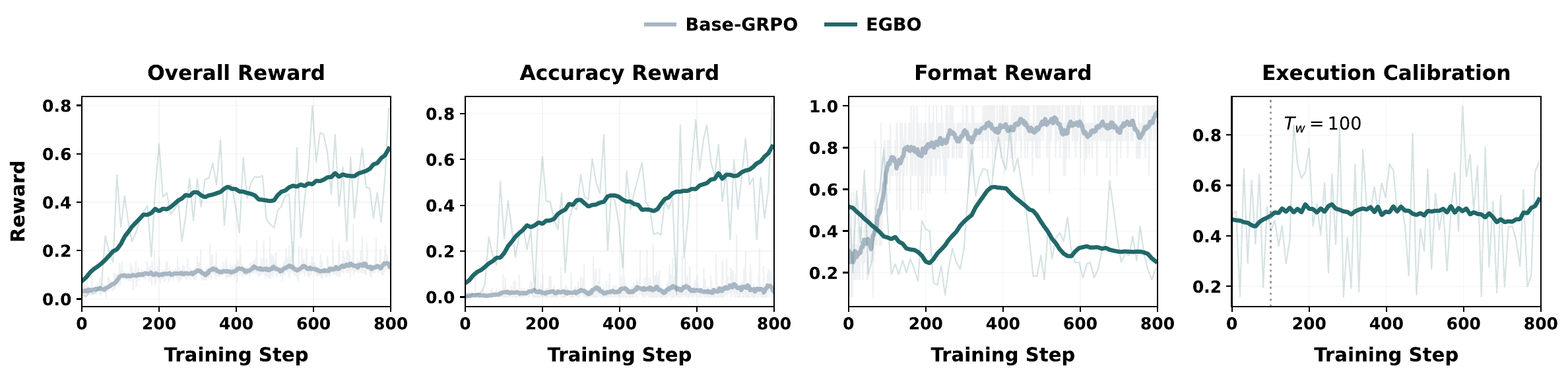}
\caption{Training-reward dynamics for Base-GRPO and EGBO. Overall Reward denotes each method's total optimization reward; Accuracy Reward and Format Reward are shared components, while Execution-Calibration Proxy Reward is specific to EGBO. Pale curves show per-update values and dark curves show rolling means. The proxy reward is excluded from EGBO's optimization objective during the first $T_w=100$ updates.}
\Description{Four panels compare Base-GRPO and EGBO during training in terms of overall reward, accuracy reward, format reward, and EGBO's execution-calibration proxy reward. Pale curves show per-update values, dark curves show rolling means, and a vertical line marks the end of the 100-update warm-up.}
\label{fig:reward_dynamics}
\end{figure*}

\paratitle{The gains are broad across datasets and extend beyond the planner-training benchmarks.}
At the dataset level, EGBO improves EM in all 12 dataset--reasoner comparisons and F1 in nine of 12. The three F1 decreases, all observed with Qwen3.5-0.8B, are limited to 0.2--0.5 percentage points. The improvements are therefore not driven by a single benchmark, although token-level gains are less uniform with the smaller reasoner. Moreover, the planner is trained on HotpotQA, 2WikiMultiHopQA, and MuSiQue but not on NQ, PopQA, or TriviaQA. Across these three training-excluded datasets, EGBO raises mean EM from 0.389 to 0.419 with Qwen3-1.7B. Mean F1 remains approximately 0.495 with the smaller reasoner but increases from 0.485 to 0.508 with the larger one. This pattern suggests cross-dataset transfer, while the near-unchanged F1 under Qwen3.5-0.8B shows that its magnitude depends on the reasoner and metric.

\paratitle{Matched gains persist across the evaluated planner scales and retrieval pipelines.}
Figure~\ref{fig:scale_retrieval} compares Qwen3-0.6B and Qwen3-1.7B planners with NaiveRAG and GFM-RAG, using Qwen3.5-0.8B as the fixed answer reasoner. EGBO improves macro-average F1 in all four matched configurations: by 1.90 and 1.88 percentage points with the 0.6B planner under NaiveRAG and GFM-RAG, and by 4.10 and 2.06 points with the 1.7B planner. At the dataset level, EGBO improves 10 of the 12 comparisons; the two exceptions both occur on MuSiQue under NaiveRAG. These results indicate that the observed benefit is not specific to one tested planner scale or retrieval pipeline. Although the gains are larger with the 1.7B planner in both retrieval settings, two planner sizes are insufficient to establish a general scaling trend. 

\subsection{Reward Dynamics During Optimization (Q2)}

Figure~\ref{fig:reward_dynamics} reports per-update rewards and their rolling means for Base-GRPO and EGBO. Both methods optimize shared accuracy and format rewards, whereas EGBO additionally introduces the execution-calibration proxy after a warm-up of $T_w=100$ updates.

\paratitle{EGBO shifts optimization beyond format compliance.}
Base-GRPO rapidly increases its format reward to approximately $0.8$ and subsequently remains near saturation, yet its accuracy reward stays close to zero throughout training. Consequently, its overall reward plateaus at a relatively low level. EGBO exhibits a markedly different allocation of reward progress. Its accuracy reward increases from roughly $0.1$ to $0.65$, and the overall reward follows a similar trajectory, despite a lower and non-monotonic format reward. The gain in EGBO's overall objective therefore aligns primarily with answer-oriented progress rather than further saturation of the easier formatting signal.

\paratitle{Execution calibration remains active after warm-up.}
Once activated, the calibration reward maintains a rolling mean of approximately $0.5$ while retaining per-update variation. This pattern indicates that the proxy neither collapses nor saturates, allowing cached execution outcomes to continue differentiating new rollouts throughout optimization. Moreover, following the mid-training fluctuations around steps $400$--$500$, both EGBO's accuracy and overall rewards recover and rise toward their highest values at the end of training, while Base-GRPO remains largely unchanged. These dynamics are consistent with the intended role of execution calibration as a persistent answer-sensitive signal: EGBO achieves stronger answer-oriented optimization than Base-GRPO without invoking the frozen reasoner inside the RL loop.

\subsection{Robustness to Retrieval Noise (Q3)}

\begin{figure}[htbp]
\includegraphics[width=\columnwidth]{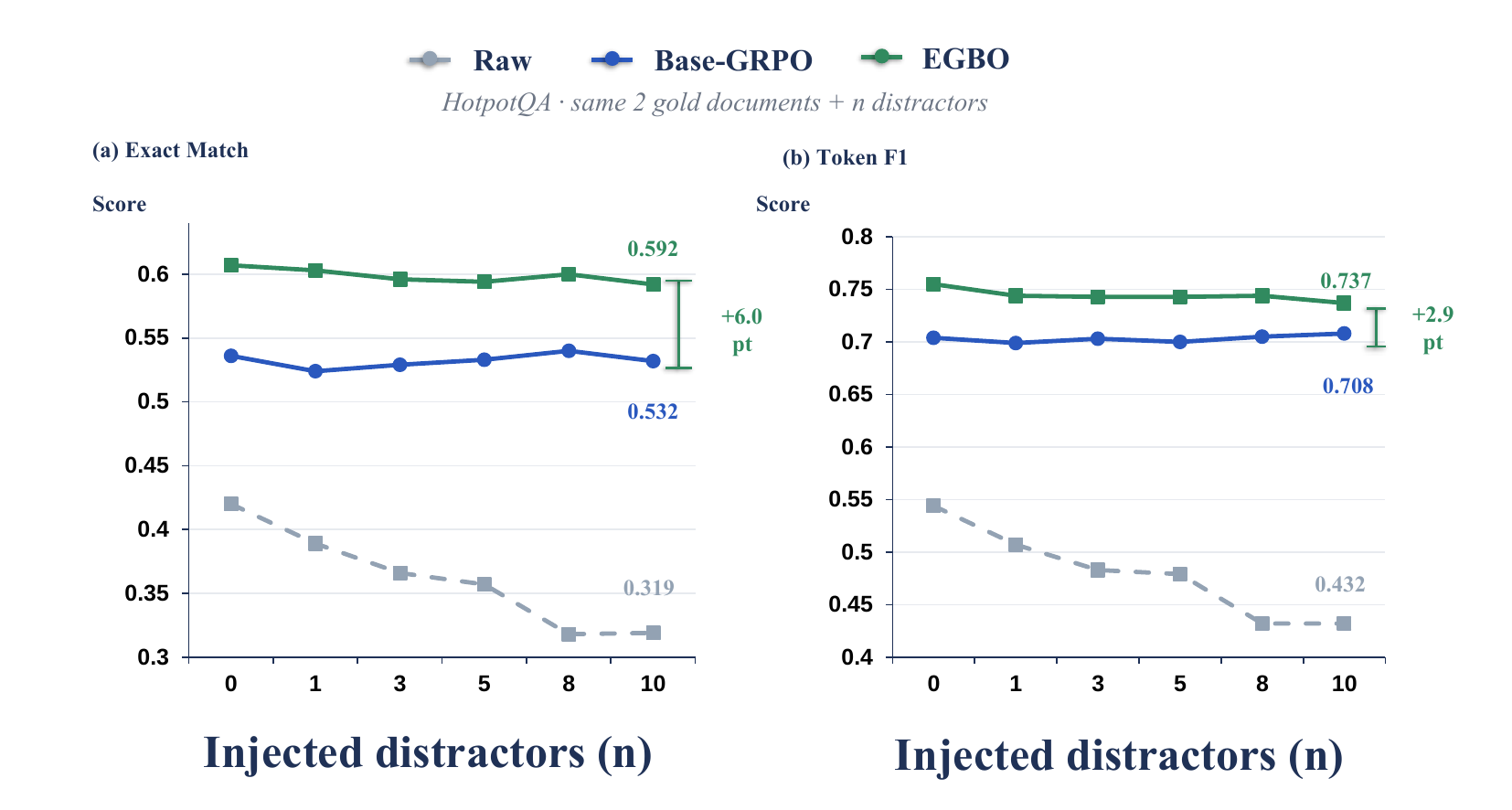}
\caption{Controlled retrieval noise on HotpotQA with a frozen Qwen3.5-0.8B reasoner. All methods receive the same two supporting documents and $n$ distractors in the same order. EGBO achieves the highest EM and F1 at every level.}
\Description{Two line charts report Exact Match and token F1 as zero to ten distractor documents are added while the two supporting documents remain fixed. EGBO achieves the highest score at every tested distractor level.}
\label{fig:distractor}
\end{figure}

Figure~\ref{fig:distractor} evaluates robustness under controlled retrieval noise. We retain the two annotated HotpotQA supporting documents and inject $n\in\{0,1,3,5,8,10\}$ randomly sampled distractors. All methods receive identical ordered contexts and use the same frozen Qwen3.5-0.8B reasoner. Performance differences therefore reflect how each method processes the same evidence.

\begin{figure}[ht]
\centering
\includegraphics[width=\columnwidth]{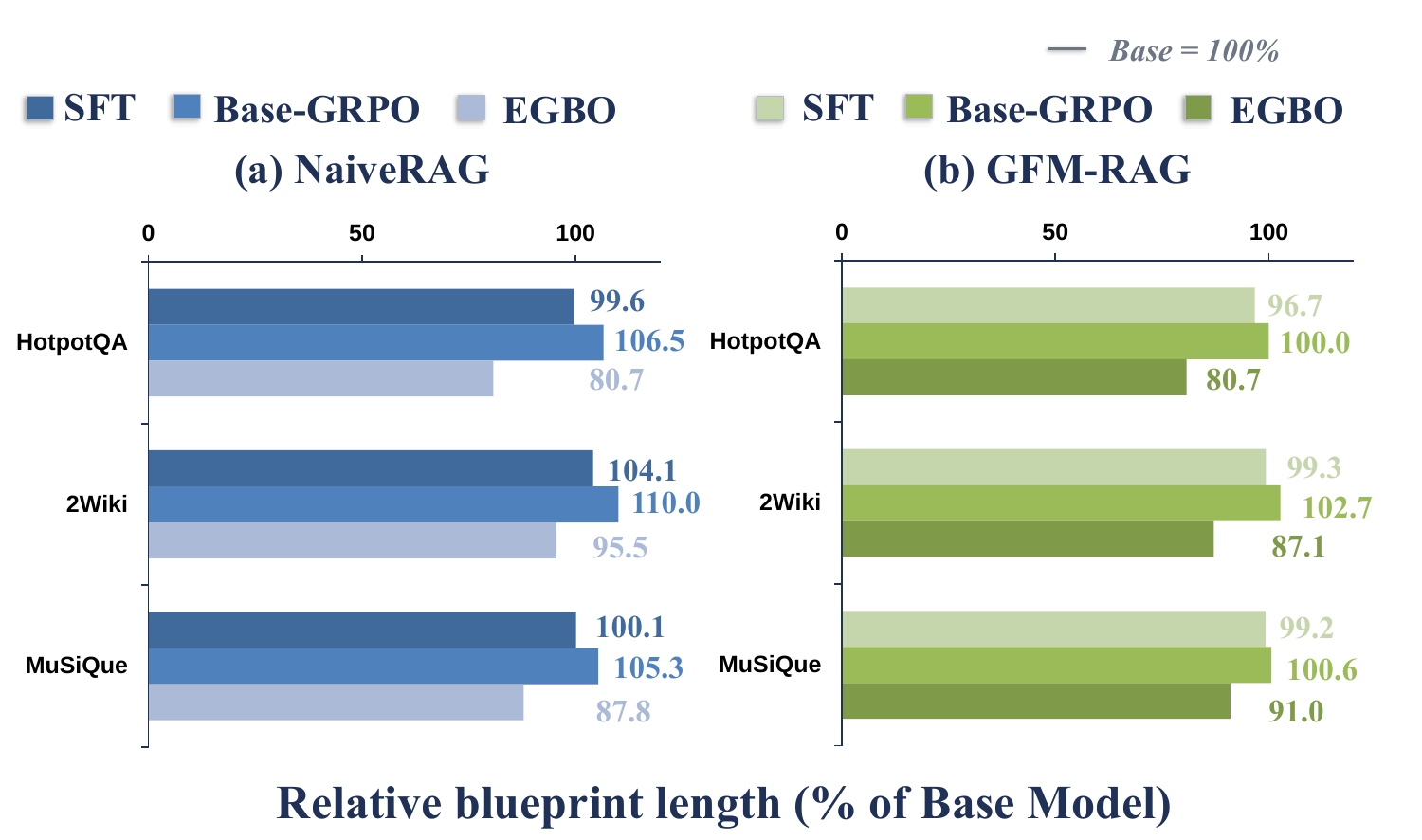}
\caption{Relative length of complete planner outputs across datasets and retrieval pipelines, normalized to the untrained Base planner within each setting (100\%). EGBO produces the shortest outputs in all six settings.}
\Description{Two grouped horizontal bar charts compare the relative output lengths of SFT, Base-GRPO, and EGBO under NaiveRAG and GFM-RAG. Lengths are normalized to the untrained Base planner at 100 percent.}
\label{fig:compactness}
\end{figure}

\paratitle{EGBO maintains the highest answer quality across the full noise range.}
EGBO consistently outperforms Raw and Base-GRPO in both EM and F1 at every distractor level. Its advantage is already evident with only the two supporting documents and persists without curve crossings as irrelevant evidence accumulates. Thus, EGBO improves not only robustness to noisy contexts but also the use of clean supporting evidence.

\paratitle{EGBO combines high performance with limited degradation.}
The Raw baseline deteriorates sharply as distractors are added: EM and F1 decrease by approximately $10.1$ and $11.3$ points, respectively, confirming that the injected documents create a meaningful interference challenge for the frozen reasoner. In contrast, EGBO declines by only $1.5$ EM points and $1.9$ F1 points, from $0.607/0.756$ at $n=0$ to $0.592/0.737$ at $n=10$. Although Base-GRPO is also relatively stable, it remains consistently below EGBO, showing that a flat degradation curve alone does not imply effective evidence use. At $n=10$, EGBO exceeds Base-GRPO by $6.0$ EM points and $2.9$ F1 points. EGBO therefore offers the strongest robustness profile, preserving the highest answer quality while limiting degradation as retrieval noise increases.

\paratitle{Automatic evidence-reference diagnostics quantify selectivity.}
At $n=10$ distractors, EGBO retains $0.980$ of the annotated support chain, compared with $0.991$ for Base-GRPO. Meanwhile, the number of detected positive distractor references per example falls from $2.33$ to $0.86$ (a $63.1\%$ reduction), and the distractor-use proxy decreases from $0.315$ to $0.130$ (a $58.7\%$ reduction). The automatic reference-alignment rules achieve $100\%$ precision and at least $98\%$ recall for support references, whereas precision for positive distractor-use detection is approximately $77\%$. These are comparative diagnostics of references in the generated blueprints, not direct measurements of the reasoner's internal evidence use; in particular, the complete blueprint also contains a planner-generated answer.

\subsection{Planner-Output Compactness (Q4)}

We examine whether EGBO changes not only answer quality but also the form of the learned reasoning interface. Figure~\ref{fig:compactness} compares the lengths of complete planner outputs across three datasets and two retrieval pipelines, normalized to the untrained Base planner within each setting ($100\%$). Table~\ref{tab:case_study} complements this aggregate analysis with a controlled example in which the retrieved evidence and frozen reasoner are identical. Importantly, none of the methods receives an explicit length reward.

\paratitle{EGBO consistently produces the most compact planner outputs.}
EGBO yields the shortest outputs in all six dataset--retrieval settings, with normalized lengths ranging from $80.7\%$ to $95.5\%$. Its average length is $88.0\%$ under NaiveRAG and $86.3\%$ under GFM-RAG, corresponding to an overall average of $87.1\%$. By comparison, SFT and Base-GRPO average $99.8\%$ and $104.2\%$, respectively, across the same settings. The consistency across datasets and retrieval pipelines indicates that EGBO's compactness is not specific to a particular evidence-acquisition strategy.

\paratitle{Compactness arises from execution grounding rather than GRPO alone.}
Base-GRPO expands planner outputs to $107.3\%$ under NaiveRAG and $101.1\%$ under GFM-RAG, whereas EGBO reduces these averages by $19.3$ and $14.8$ percentage points, respectively. Thus, policy optimization alone does not explain the shorter outputs. Because EGBO receives no length incentive while simultaneously improving QA accuracy, its compactness is unlikely to reflect indiscriminate truncation; instead, it is consistent with execution-grounded supervision favoring less redundant reasoning interfaces.

\paratitle{A controlled case study illustrates how evidence organization affects execution.}
The question requires comparing the countries associated with two entities, and the retrieved evidence already contains both necessary facts: Nasamkhrali is located in Georgia, whereas Marufabad is located in Iran. Raw RAG presents these facts as separate passages, leaving the entity--country alignment and subsequent comparison implicit. The frozen reasoner consequently answers incorrectly despite having complete supporting evidence, illustrating the gap between evidence availability and downstream usability. EGBO introduces no new evidence; instead, it reorganizes the same facts into an explicit relational blueprint---Nasamkhrali $\rightarrow$ Georgia and Marufabad $\rightarrow$ Iran---that exposes the comparison required by the question. Given this blueprint, the same frozen reasoner correctly concludes that the two locations are in different countries. EGBO's advantage therefore comes not from additional knowledge or reasoner capacity, but from a more compact, execution-ready interface that enables the same reasoner to use unchanged evidence more effectively.

\begin{table}[t]
\centering
\caption{Case study with identical retrieved evidence and the same frozen reasoner.}
\label{tab:case_study}
\small
\begin{tabular}{p{0.95\columnwidth}}
\toprule
\textbf{Query:}
Are Nasamkhrali and Marufabad located in the same country?
\vspace{3pt}\\
\textbf{Retrieved evidence:}
Nasamkhrali is located in Georgia;
Marufabad is located in Iran.
\\
\midrule
\textbf{Raw RAG:}
The retrieved passages are directly provided to the frozen reasoner.
Although both entity--country facts are present, their relations are not
explicitly organized for comparison, resulting in an incorrect answer.
\\
\midrule
\textbf{EGBO:}
The planner generates an evidence blueprint that organizes the same facts
into an explicit relation structure:
\[
\text{Nasamkhrali}\rightarrow\text{Georgia},
\quad
\text{Marufabad}\rightarrow\text{Iran}
\]
The frozen reasoner correctly infers that the two locations are not in
the same country.
\\
\bottomrule
\end{tabular}
\end{table}

\section{Conclusion}
\label{sec:conclusion}

This work isolates post-retrieval reasoning-interface optimization as a distinct learning problem: the retrieved evidence and downstream reasoner remain fixed, while only the intermediate blueprint planner is optimized. We introduced EGBO, which decouples execution calibration from repeated policy optimization. Rather than invoking the frozen reasoner for every rollout, EGBO executes a finite set of candidate blueprints once, stores their realized utilities in static question-local caches, and transfers these utilities to new rollouts through similarity-weighted matching. This design provides execution-grounded supervision during GRPO while updating only the planner and requiring no additional reasoner calls inside the optimization loop.
Across six QA datasets and two frozen reasoners, EGBO improves macro-average EM and F1 over the strictly matched Base-GRPO control and achieves the strongest aggregate performance among the evaluated methods. Its gains persist across planner scales and retrieval pipelines and extend to three datasets excluded from planner training. Under controlled HotpotQA distractor injection, EGBO retains the highest answer quality among the compared methods; automatic reference-alignment diagnostics show fewer detected distractor references while retaining high support-chain coverage, and planner-output analyses show shorter complete blueprints. Since the complete blueprint includes both structured evidence and a planner-generated answer, the current experiments do not isolate which component accounts for the downstream gains. Future work can evaluate answer-removed blueprints, behavior-aware utility transfer, and adaptive execution calibration under bounded execution budgets. More broadly, EGBO shows that RAG quality depends on both evidence retrieval and reasoner-aware evidence organization.

\begin{acks}
This work was supported in part by the National Key Research and Development Program of China under Grant No. 2025YFC3309100, in part by the Zhejiang Provincial Natural Science Foundation under Grant No. LQN26F020049, and in part by the Open Project of the State Key Laboratory of AI Safety.
\end{acks}

\section*{Ethical Considerations}
\label{sec:ethics}

EGBO inherits potential biases and failure modes from the retrieval corpus and the frozen answer reasoner. Since cached execution utilities are derived from reasoner outputs, systematic errors may be propagated to the planner as optimization signals. Moreover, better evidence organization does not guarantee factual correctness; biased or misleading retrieved documents may produce answers that appear better supported without being more reliable.
These risks are important in high-stakes applications, where incorrect but well-structured evidence may influence decisions. Mitigation requires verification of source provenance, protection of sensitive data, adversarial document filtering, and traceable links between blueprint statements and supporting passages. Retrieval, reasoning, and reward mechanisms should be evaluated for systematic failures before deployment, with human oversight and independent factual verification in high-stakes settings.

\bibliographystyle{ACM-Reference-Format}
\bibliography{references}
\end{document}